\documentclass[twocolumn,aps,superscriptaddress,nofootinbib]{revtex4-2}

\usepackage{subfiles}
\usepackage{graphicx}
\usepackage{amsmath,amssymb,amsfonts}
\usepackage{amsthm}
\usepackage{pgf}
\usepackage{algorithmic}
\usepackage{textcomp}
\usepackage[dvipsnames]{xcolor}
\usepackage{soul}
\usepackage{url}
\usepackage{hyperref}
\usepackage{mathtools}
\usepackage[capitalise]{cleveref}
\usepackage{booktabs}
\usepackage[T1]{fontenc}
\usepackage{longtable}

\begin{document}
\title{The Simplex Potts Machine for Combinatorial Optimization}

\author{Robbe De Prins}
\affiliation{Photonics Research Group, Ghent University -- imec, Ghent, Belgium}

\author{Siebe Arnout}
\affiliation{IDLab-Design, Ghent University -- imec, Ghent, Belgium}

\author{Karim Khalil}
\affiliation{Photonics Research Group, Ghent University -- imec, Ghent, Belgium}
\affiliation{Faculty of Engineering, Ain Shams University, Cairo, Egypt}

\author{Gertjan Coudyzer}
\affiliation{IDLab-Design, Ghent University -- imec, Ghent, Belgium}

\author{Thomas Van Vaerenbergh}
\affiliation{Large-Scale Integrated Photonics Lab, Hewlett Packard Labs, HPE Belgium, Diegem, Belgium}

\author{Peter Bienstman}
\affiliation{Photonics Research Group, Ghent University -- imec, Ghent, Belgium}

\begin{abstract}
Combinatorial optimization (CO) lies at the core of numerous scientific and industrial challenges. Ising machines (IMs) are promising hardware accelerators for CO, but they rely on binary decision variables. In contrast, many complex CO problems are naturally expressed with variables that take on $k>2$ categorical states. Typical examples are scheduling, resource allocation, and the traveling salesperson problem. This mismatch motivated the introduction of Potts machines (PMs) as multi-state extensions of IMs. Yet, our earlier study showed that existing analog PMs underperform IMs, even for multi-state CO problems. Here we show that the cause lies in how these machines represent the $k$ states, making some state transitions easier than others. We introduce the simplex Potts machine (SPM), which removes this bias through a symmetric state geometry and discretized variable interactions. On the standard Gset benchmark for Max-$k$-Cut (up to 20,000 variables), the SPM reaches all proven optima and improves 98 of the best known solutions, surpassing not only IMs but even dedicated software heuristics, with an advantage that grows with $k$. Importantly, the SPM is well suited for dedicated hardware. Unlike probabilistic PMs, it updates all variables simultaneously, even on densely connected problems. Moreover, it avoids the multi-bit data converters that dominate the cost of many analog in-memory solvers. We first implement the SPM on a digital FPGA, solving problems orders of magnitude faster and more energy-efficiently than on a CPU. We then design a continuous-time analog CMOS circuit with potential for even larger gains, and verify it at the transistor level. 
Using analog variables that communicate digitally, the SPM pairs energy efficiency with scalability while reaching state-of-the-art solution quality, opening a path to multi-state hardware accelerators for real-world CO.
\end{abstract}

\maketitle

\section{Introduction}
\label{sec:intro}
Combinatorial optimization (CO) problems are ubiquitous in industry and society. They arise wherever the best option must be chosen from a finite but vast set of possibilities: from routing traffic~\cite{neukart2017traffic} and scheduling power generation~\cite{padhy2004unit} to selecting investment portfolios~\cite{chang2000heuristics,rosenberg2016solving} and planning deliveries~\cite{dantzig1959truck,toth2014vehicle}, and equally in chip design, telecommunication networks, manufacturing and healthcare~\cite{korte2018combinatorial}. In these problems, the goal is to assign each decision variable one of several discrete values so as to minimize a cost function.
As the problem size increases, the volume of the configuration space typically scales exponentially or super-exponentially, making it exceptionally challenging to develop efficient algorithms to solve them. Yet, better CO solutions are worth a lot: UPS's route optimizer alone was estimated to save 10 million gallons of fuel and 100,000 tons of $\text{CO}_2$ per year \cite{holland2017ups}. Finding better solutions used to get cheaper with every processor generation, but transistor scaling is slowing down. To address this, the research community has increasingly turned toward specialized hardware accelerators, striving to extract high-quality solutions while strictly managing both latency and power consumption.

Ising machines (IMs) are prominent and promising hardware accelerators that solve CO problems by translating them into the task of minimizing a real-valued energy function with binary variables:
\begin{equation}
\mathcal{H}_\text{Ising}(\boldsymbol{\sigma})= - \sum_{i<j}^N J_{ij} \sigma_i \sigma_j -\sum_{i=1}^N h_i \sigma_i.
\label{eq: Ising hamiltonian}
\end{equation}
In this Ising model, $\sigma_i \in \{-1,+1\}$ denote the Ising spins, while the configurable parameters $J_{ij}$ and $h_i$ define the real-valued coupling strengths and applied external fields. By appropriately setting the values of $J_{ij}$ and $h_i$, any problem within the NP complexity class can be embedded into hardware with mere polynomial overhead \cite{lucas2014ising}. The optimization process is then executed dynamically: as the IM's spins relax toward their ground state, they naturally arrive at a configuration that represents a high-quality solution to the encoded problem. Many hardware implementations of IMs exist today, and we refer to Ref.~\cite{mohseni2022ising} for an overview.

While IMs provide a powerful computational paradigm, they are fundamentally constrained by their binary nature.
Many real-world CO problems involve decisions among $k > 2$ options: each event in a timetable is scheduled in one of $k$ time slots, each stop in a vehicle routing problem is served by one of $k$ vehicles, etc.
Forcing such decisions into binary formulations requires several binary
variables per decision variable together with penalty constraints (through one-hot encoding \cite{lucas2014ising} or alternative strategies \cite{dominguez2023encoding}), which squander hardware resources and artificially complicate the optimization landscape \cite{de2026improved}. This inefficiency motivates the use of Potts machines (PMs), which minimize the so-called standard Potts model:
\begin{equation}
    \mathcal{H}_\mathrm{Potts}(\boldsymbol{s}) = -\sum_{i<j}^N J_{ij} \,\delta(s_i, s_j).
    \label{eq: standard potts hamiltonian}
\end{equation}
Here, $s_i \in \{1,\dots,k\}$ denote the Potts spins, $J_{ij}$ their coupling strengths, and $\delta$ the Kronecker delta function.

Our earlier work provided the first benchmark study of analog PMs and showed that they underperform with respect to an IM baseline, even in regimes where they are presumed advantageous~\cite{frederiksen2026comparative}. It also showed that their performance drops sharply when the number of states increases from $k=3$ to $k=4$.
The reason for this drop is that these machines minimize a different energy function than intended. Instead of the standard Potts model of \cref{eq: standard potts hamiltonian}, they minimize the clock Potts model, which replaces the Kronecker delta by $\cos(\theta_i-\theta_j)$, with $\theta_i = 2\pi s_i/k$. For $k = 3$, the two are equivalent (up to an offset and a rescaling), so the substitution is harmless. They do differ for $k>3$, precisely where the benchmark shows the drop.
The recently proposed oscillator Potts machine (OPM) removes this discrepancy by targeting the standard Potts model directly, which improves PM performance~\cite{cheng2025ising}. Yet, by adding the OPM to our earlier benchmark, we show here that it still falls short of the IM baseline (\cref{fig:solver_comparison}a, discussed in \cref{sec:benchmark_results}).

We attribute this remaining gap to the way the OPM represents the Potts states, which it shares with earlier analog PMs. Indeed, the Potts states are encoded in a phase variable, so they are arranged on a circle. A spin is then more easily pushed into an adjacent state than into a distant one, which artificially biases the spin updates.

\begin{figure}
    \centering
    \includegraphics[width=\linewidth]{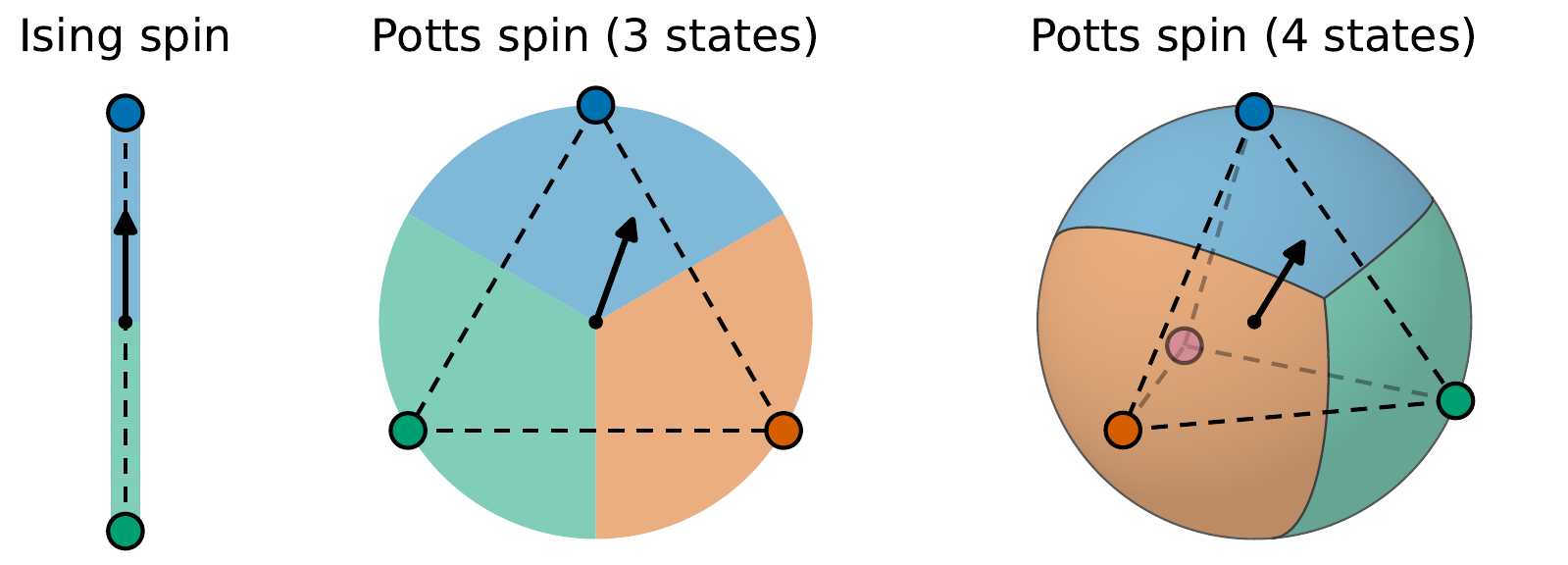}
    \caption{Simplex Potts spins with $k \in \{{2,3,4}\}$ discrete states (left to right). The $k=2$ model corresponds to the Ising case. The discrete states of the spins lie at the corners of a regular ($k{-}1$)-dimensional simplex (dashed lines).
    Each spin is a continuous vector, and the shaded regions show which discrete state is nearest. These regions are cut off for visualization only, as the length of the continuous spins is not constrained by the model. Since all corners of the simplex are equally far apart, no transition between states is favored over another.
    }
    \label{fig: concept spins combined}
\end{figure}

In this paper, we propose the simplex Potts machine (SPM), which removes this bias. It represents the $k$ states of each Potts spin as the corners of a regular $(k{-}1)$-dimensional simplex, i.e., an equilateral triangle for $k=3$, a regular tetrahedron for $k=4$, and so on (\cref{fig: concept spins combined}). Every state is thus equally far from all other states, so no transition between states is favored over another. Each spin is a continuous vector within this geometry. Unlike the unit-amplitude phases of the OPM, these vectors can vary in length. In analog machines whose spins interact through such variable amplitudes, unequal amplitudes distort the energy landscape that the dynamics minimize. This is a known problem of many analog IMs~\cite{leleu2019destabilization} and also affects earlier PMs whose amplitudes are not fixed~\cite{kalinin2018simulating,honari2022combinatorial,frederiksen2026comparative}.
The SPM avoids it by discretizing the interactions: the spins only inform each other of which simplex corner they are currently closest to, without exchanging their continuous state.
For $k=2$, the discrete state is simply the sign of the spin, so the SPM generalizes the spin-sign interactions that have proven effective in analog IMs~\cite{goto2021high,de2025incorporating,deprins2025higher} to $k>2$ states.

Through benchmarking, we show that the SPM not only surpasses the OPM and the IM baseline, but also improves many of the current records in solution quality held by state-of-the-art software heuristics.
We first apply the SPM to Max-$k$-Cut, the native problem for PMs, which asks to divide the vertices of a graph into $k$ groups such that as many edges as possible connect different groups (i.e., maximizing the so-called cut value). This problem is essentially the optimization variant of graph coloring with $k$ colors.
On the well-established Gset graphs, with up to 20,000 vertices, 25 of the 213 best known cut values for $k \in \{3,4,5\}$ have been proven to be the highest possible, and the SPM reaches all of them. The SPM even improves 98 of the other 188 record values.
Moreover, its advantage grows with $k$, which matters because many practical problems involve a large number of states.
We also apply the SPM to a protein design problem, in which a Potts model with 20 states per variable and dense, state-dependent couplings scores candidate protein sequences. The SPM recovers the best sequence of a prior study~\cite{fram2024simultaneous} with about 50 times fewer sequential update steps than the parallel tempering procedure used there.

The SPM achieves all of this with a single differential equation, whereas the best software heuristics combine several code-based search operators~\cite{ma2017multiple,shao2026parallel}. This makes the SPM well suited to dedicated hardware. Two further properties strengthen this.
First, as already mentioned, although each spin evolves as an analog quantity, it only shares its discrete state with the other spins (i.e., which corner of the simplex it is currently closest to), and never its continuous value. This keeps spin interactions cheap and scalable in hardware.
Second, all of the SPM's spins update simultaneously, regardless of the graph density, which is not possible for probabilistic machines such as p-dits. These can only update non-interacting variables in parallel, so that their parallelism decreases as the graph becomes denser~\cite{aadit2022massively,duffee2025pdits,callahanCoray2026restoring}.

We demonstrate the SPM's potential for hardware acceleration on two platforms. First, we implement the SPM on an FPGA. It reaches optimal solutions about $100\times$ faster and with about $1000\times$ less energy than a CPU. Second, we design a continuous-time analog SPM circuit in a 28\,nm CMOS process. Unlike many other analog in-memory solvers, which spend most of their area and power on multi-bit ADCs and DACs~\cite{shafiee2016isaac,cai2020power}, our design needs no such converters. In the SPM, deciding which corner is closest only requires a comparator circuit, without converting any analog value into a multi-bit number (details in \cref{sec:hardware_implementations}). The output directly steers the other spins without needing DACs. Because the exchanged signals are digital, the SPM also remains compatible with digital scaling techniques, such as decomposing large problems across tiles~\cite{hutchinson2024fpia,bhat2024hofpia,aadit2026}.

The SPM thus combines state-of-the-art solution quality with a highly favorable profile for hardware acceleration. It unites the energy efficiency of analog computing with the scalability of digital solvers, without sacrificing parallelism. This opens a path to multi-state hardware accelerators for real-world combinatorial optimization.

\section{The simplex Potts model}
\label{sec:simplex_potts_model}
In the SPM, each Potts spin $i$ is represented by a continuous vector $\bar{v}_i \in \mathbb{R}^{k-1}$, and its $k$ discrete states by the corners of a regular $(k{-}1)$-dimensional simplex centered at the origin (\cref{fig: concept spins combined}). We denote by $\bar{e}_1, \dots, \bar{e}_k$ the unit vectors that point from the origin to these corners. The discrete state $s_i$ of spin $i$ is the state whose corner is nearest to $\bar{v}_i$ (indicated by the shaded regions in \cref{fig: concept spins combined}), and the map $\bar{\pi}$ returns the corresponding unit vector: $\bar{\pi}(\bar{v}_i) = \bar{e}_{s_i}$.

We let spin $i$ evolve by the following differential equation:
\begin{equation}
\frac{d\bar{v}_i}{dt}= (\alpha - 1) \bar{v}_i
+ \beta \sum_{j=1}^N J_{ij} \,\bar{\pi}(\bar{v}_j)
+ \bar{\eta} ~.
\label{eq:SPM update eq}
\end{equation}
Here, $\alpha$ denotes the gain, where higher values indicate a stronger repulsion from the origin.
$\beta$ denotes the coupling strength, which follows a commonly used linear annealing scheme \cite{paper_Ganguli,PaperJacob_UsingContinuationMethods}.
Each connected spin $j$ contributes a coupling impulse that drives spin $i$ to adopt the same discrete Potts state ($J_{ij}>0$) or a different one ($J_{ij}<0$). By doing so, the corresponding terms in \cref{eq: standard potts hamiltonian} are minimized.
Because $\bar{\pi}$ returns a simplex corner, driving spin $i$ away from state $a$ means driving it along $-\bar{e}_a$. The simplex is centered at the origin, so $-\bar{e}_a = \sum_{b\neq a} \bar{e}_b$, meaning the impulse favors none of the remaining states.
$\bar{\eta}$ denotes stochastic noise.
On both CPU and FPGA, we will integrate \cref{eq:SPM update eq} using the Euler-Maruyama method (more details in \cref{sec: supp simulation}).

For $k=2$, the simplex reduces to a line segment with corners $\pm 1$, and $\bar{\pi}$ reduces to the sign function. \cref{eq:SPM update eq} then describes an analog IM in which the spins interact through their signs rather than their continuous amplitudes. Such spin-sign-based interactions were first introduced in discrete simulated bifurcation~\cite{goto2021high}. In earlier work, we showed that they outperform amplitude-based interactions, because they prevent unequal spin amplitudes from distorting the energy that the dynamics minimize \cite{de2025incorporating,deprins2025higher}. The SPM extends this qualitative property to $k>2$ states.
The discretized interactions ensure that unequal amplitudes do not distort the energy landscape, and together with the simplex geometry they ensure that no transition between states is favored over another. These properties form the basis for the performance gains demonstrated in the next section.

\section{Benchmark results}
\label{sec:benchmark_results}
In this section, we benchmark the solution quality of the SPM through numerical simulation. We first provide a broader performance overview by comparing the cut values obtained by a set of representative analog PMs and an analog IM, thereby extending the set of models considered in our prior study \cite{frederiksen2026comparative}. This initial comparison considers the Max-4-Cut problem on the first five graph instances from the Gset benchmark suite. Afterwards, we apply the SPM to the entire Gset suite, demonstrating that it surpasses many of the current state-of-the-art values for Max-$k$-Cut for $k \in \{3,4,5\}$.

\begin{figure*}[tb]
    \centering
    \input{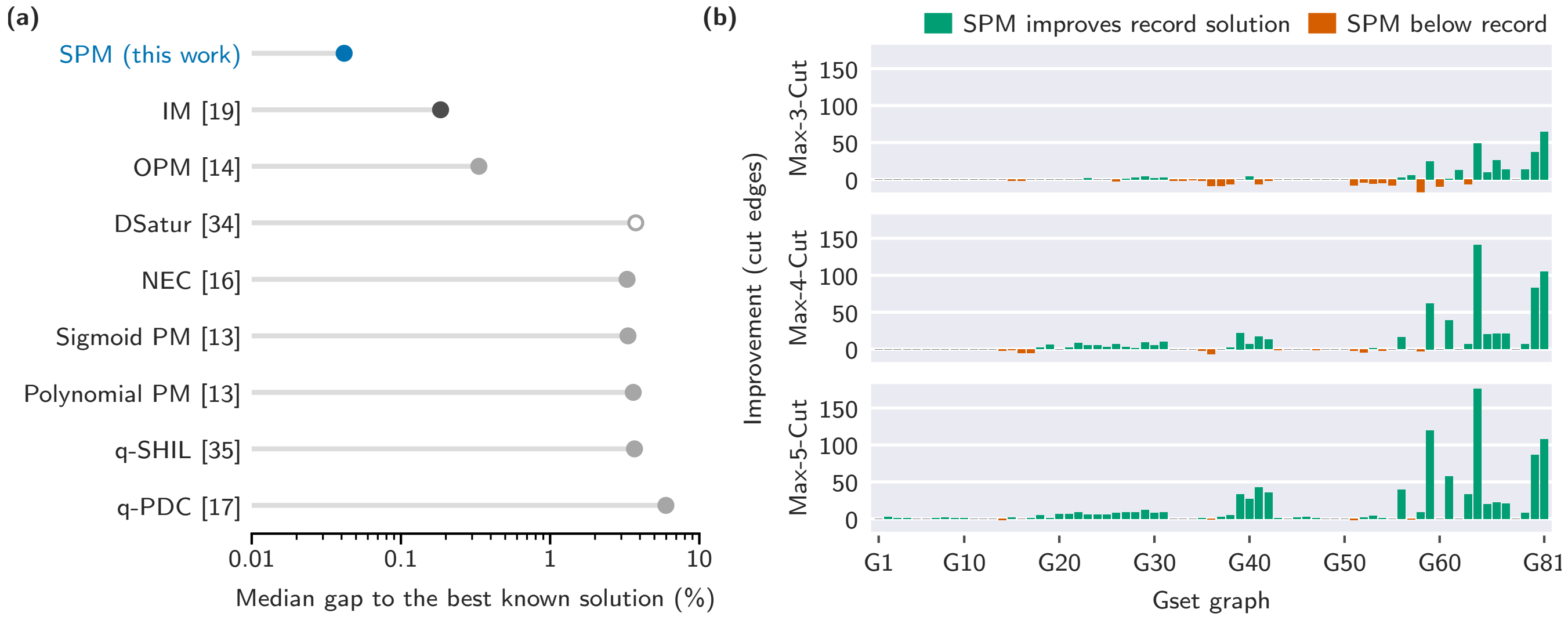}
    \caption{
    (a) Performance comparison of multiple solvers applied to the Max-4-Cut problem on the first five instances of the Gset benchmark set~\cite{Gset}.
    Extending our previous PM evaluation~\cite{frederiksen2026comparative}, this analysis incorporates the SPM, OPM, and DSatur. Each dot shows the median gap to the best known results prior to this work~\cite{ma2017multiple, shao2026parallel, garvardt2024parameterized}, taken over 100 runs per instance.
    (b) SPM improvements in Max-$k$-Cut solution quality on the complete Gset benchmark set. Each bar shows the SPM's best cut value minus the best value reported before this work~\cite{ma2017multiple, shao2026parallel, garvardt2024parameterized}. Green bars mark improvements, which become more frequent and larger as $k$ increases.
    The SPM improves, ties, and falls below the previous best value for 19/32/20 instances at $k{=}3$, 30/29/12 at $k{=}4$, and 49/18/4 at $k{=}5$.
    The underlying cut values are listed in \cref{tab:combined_cut_values}, where it is also shown that the SPM reaches all 25 proven optima, i.e., cut values that are known to be impossible to improve further.
    }
    \label{fig:solver_comparison}
\end{figure*}

\cref{fig:solver_comparison}a visualizes the median solution quality of multiple solvers for the Max-4-Cut problem. The underlying distributions are shown in \cref{fig:supp_solver_comparison_per_instance}.  The performance is expressed as the gap between their obtained cut values and the best values reported prior to this work~\cite{ma2017multiple, shao2026parallel, garvardt2024parameterized}. We expand upon our prior study \cite{frederiksen2026comparative} by including the SPM, OPM \cite{cheng2025ising}, and DSatur \cite{brelaz1979new} solvers. DSatur is a greedy algorithm that assigns the vertices one by one, giving priority to the vertex whose neighbors already use the most distinct states (its degree of saturation). We include it as a naive baseline to demonstrate that it achieves roughly the same solution quality as the PMs displayed below it (NEC, sigmoid PM, polynomial PM, q-SHIL) and outperforms q-PDC. As mentioned, the limited performance of these earlier PMs stems from their implementation of the clock Potts model rather than the standard Potts model, as only the latter aligns with the actual optimization objective. The OPM does implement the standard Potts model and therefore clearly improves on the earlier PMs. It still falls short of the IM baseline, however, which we attribute to its spin representation, inherited from earlier analog PMs: the Potts states are arranged on a circle, so a spin is more easily pushed into an adjacent state than into a distant one. This artificially biases the spin updates toward neighboring states.
Finally, the SPM reaches a median gap of only 0.04\%: a typical SPM run comes within 0.04\% of the best results that state-of-the-art software heuristics have ever reported~\cite{ma2017multiple, shao2026parallel, garvardt2024parameterized}.

While these state-of-the-art heuristics combine several code-based search operators, such as reassigning several variables at once, the SPM achieves the reported results with a single differential equation that updates all spins simultaneously, allowing it to be implemented directly in dedicated hardware (\cref{sec:hardware_implementations}). Importantly, the SPM is also complementary to software heuristics: in future work, an SPM chip could act as a hardware accelerator, with software supplying the higher-level strategy that steers it (also referred to as a meta-heuristic).

\cref{fig:solver_comparison}b shows the highest solution quality obtained by the SPM for Max-$k$-Cut ($k \in \{3,4,5\}$) on the complete Gset benchmark set~\cite{Gset}. Each bar shows the difference between the SPM's best cut value and the best value reported before this work~\cite{ma2017multiple, shao2026parallel, garvardt2024parameterized}. The underlying cut values are listed in \cref{tab:combined_cut_values}. For many instances, the SPM surpasses the best results previously reported in the literature (green bars). Moreover, its improvements generally increase with $k$. This contrasts with the OPM, whose performance generally degrades as $k$ increases~\cite{cheng2025ising}. As discussed above, we attribute this difference to the spin representation: the simplex treats all Potts states equally, whereas cyclic phase variables do not. The sustained performance of the SPM at higher $k$ is of high practical importance, as industrial combinatorial optimization problems typically require large $k$.

\section{Hardware implementations}
\label{sec:hardware_implementations}

\begin{figure*}[tb]
    \centering
    \includegraphics[width=\linewidth]{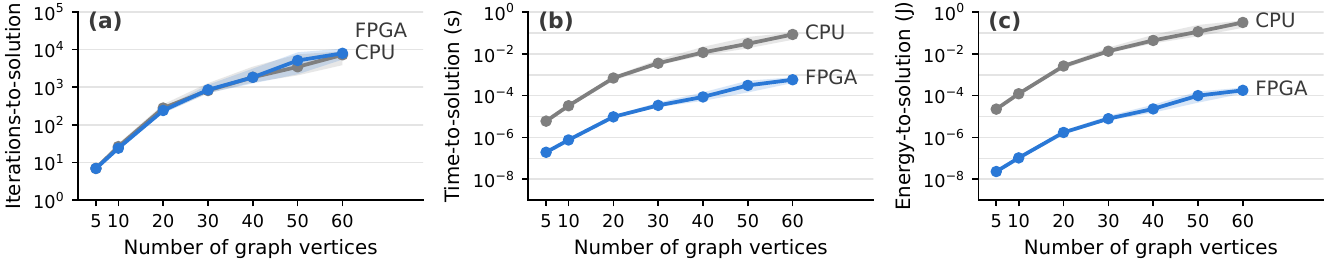}
\caption{(a) Iterations-, (b) time-, and (c) energy-to-solution of the SPM on a CPU and an FPGA, for Max-4-Cut on Erdős–Rényi graphs with known optimal solutions~\cite{deprins2025rudygraphs,wiegele2007biqmac}.
Data points show the median over 10 graphs of each size, and the shaded regions the interquartile range.
The FPGA reaches the optimal solution in about the same number of iterations as the CPU, while being about 100$\times$ faster and using about $1000\times$ less energy.
}
    \label{fig: FPGA: TTS and ETS}
\end{figure*}

For implementation, it is convenient to rewrite \cref{eq:SPM update eq} using $k$ linearly dependent components per spin instead of the $k{-}1$ original coordinates. Following the procedure of \cref{sec: supp component form}, we get:
\begin{equation}
\frac{d x_{i,q}}{dt}= (\alpha-1)\, x_{i,q} + \tilde{\beta} \sum_{j=1}^N J_{ij} \left( k\, \delta(q,s_j)-1 \right) + \eta_{i,q} ~,
\label{eq: SPM component form (main text)}
\end{equation}
where $x_{i,q}=\bar{v}_i \cdot \bar{e}_q$ is the projection of $\bar{v}_i$ onto the corner vector $\bar{e}_q$, and $\tilde{\beta}=\beta/(k-1)$. The discrete state of spin $j$ is now $s_j=\arg\max_q x_{j,q}$, so the nearest-corner map $\bar{\pi}$ reduces to selecting the largest component, i.e., a winner-take-all operation, which is a common analog building block.

For simplicity, this section focuses on unweighted graph instances, for which $J_{ij}=-w_{ij}$ with $w_{ij}=1$ if spins $i$ and $j$ are connected and $w_{ij}=0$ otherwise. Note that both the FPGA and the analog design can easily be extended beyond this case. \cref{eq: SPM component form (main text)} now simplifies to:
\begin{equation}
\frac{d x_{i,q}}{dt}= (\alpha-1)\, x_{i,q} - \tilde{\beta} \left( k\, n_{i,q} - d_i \right) + \eta_{i,q} ~,
\label{eq: SPM component form (main text UNWEIGHTED)}
\end{equation}
where $n_{i,q}=\sum_j w_{ij}\,\delta(q,s_j)$ is the number of neighbors of spin $i$ that are currently in state $q$. $d_i=\sum_j w_{ij}$ is the degree of spin $i$. Each component of a spin is thus pushed down in proportion to how many of its neighbors are in the corresponding state, so that the spin is driven toward the state that is least common among its neighbors.

\subsection{FPGA implementation}
We implement \cref{eq: SPM component form (main text UNWEIGHTED)} on a Xilinx Virtex UltraScale+ FPGA. The design integrates the equation with the Euler-Maruyama method in 16-bit fixed-point arithmetic and updates all spins in parallel. For each spin, the coupling term only requires counting how many neighbors are in each state, which is done by an adder tree. The time step, the gain $\alpha-1$, and the noise amplitude are powers of two, so that they reduce to bit shifts. 

\Cref{fig: FPGA: TTS and ETS} compares the FPGA with a double-precision CPU implementation of the SPM. Both need about the same number of iterations to reach the optimal solution (\cref{fig: FPGA: TTS and ETS}a), so the reduced precision of the FPGA does not compromise the solution quality of the SPM. The speedup of the FPGA thus comes entirely from the time per iteration. As a result, the FPGA reaches the optimal solution about $100\times$ faster (\cref{fig: FPGA: TTS and ETS}b) and, according to our power estimates, with about $1000\times$ less energy (\cref{fig: FPGA: TTS and ETS}c).

The design scales to much larger graphs than those in \cref{fig: FPGA: TTS and ETS}. Its logic grows by about 270 lookup tables per vertex and 3 per edge, so for sparse graphs such as the Gset graphs it is dominated by the number of vertices. For the Gset graph G55, with 5000 vertices and 12\,498 edges, the design still fits and routes on the FPGA, using 77\% of its logic. However, in our current single-FPGA implementation, Gset graphs with 7000 or more vertices exceed the available logic. Currently, we tested solution quality up to 800 vertices (Gset graph G1), which reproduced the best known value reported in \cref{tab:combined_cut_values}.

\subsection{Analog design and simulation}

\begin{figure*}[tb]
    \centering
    \includegraphics[width=\linewidth]{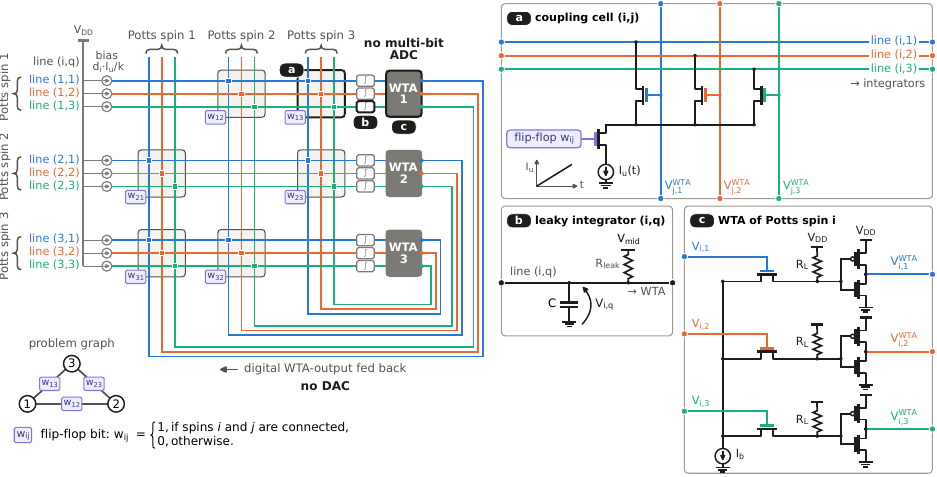}
    \caption{
    An example of an analog SPM circuit, visualized for 3 Potts spins with $k=3$ states each. Each coupling cell (a) holds one flip-flop bit $w_{ij}$, shared by the $k$ state paths and switched by the neighbor's winner-take-all (WTA) output. Leaky integrators (b) and source-coupled WTA cells (c) close the loop without multi-bit ADCs or DACs.
    }
    \label{fig:analog_design}
\end{figure*}

\cref{eq: SPM component form (main text UNWEIGHTED)} maps directly onto a continuous-time analog circuit. \cref{fig:analog_design} shows one possible realization, for three Potts spins with $k=3$ states each.
Each component $x_{i,q}$ is represented by the voltage $V_{i,q}$ of a line, which is integrated on a capacitor $C$ with a leak resistor $R_\mathrm{leak}$ (\cref{fig:analog_design}b). For every spin, a winner-take-all (WTA) cell selects the line with the highest voltage and outputs a one-hot digital signal $V^\mathrm{WTA}_{i,q}$, i.e., a single output voltage is high and its index $q$ is the discrete state $s_i$ (\cref{fig:analog_design}c). The coupling cell of spins $i$ and $j$ stores the bit $w_{ij}$ and, if $w_{ij}=1$, draws a unit current $I_\mathrm{u}$ from line $(i,s_j)$ (\cref{fig:analog_design}a).
Together with a bias current $d_i I_\mathrm{u}/k$ on every line, Kirchhoff's current
law gives:
\begin{equation}
C\,\frac{dV_{i,q}}{dt} = \frac{V_\mathrm{mid}-V_{i,q}}{R_\mathrm{leak}}
- I_\mathrm{u}\sum_{j=1}^N w_{ij}\,\tilde{V}^\mathrm{WTA}_{j,q} + \frac{d_i\, I_\mathrm{u}}{k} ~,
\label{eq: analog circuit}
\end{equation}
where $\tilde{V}^\mathrm{WTA}_{j,q}\in\{0,1\}$ is the logic value of
$V^\mathrm{WTA}_{j,q}$, i.e., the state of the switch it drives.
Since $\sum_j w_{ij}\tilde{V}^\mathrm{WTA}_{j,q}=n_{i,q}$, this is
\cref{eq: SPM component form (main text UNWEIGHTED)} with $x_{i,q}=V_{i,q}-V_\mathrm{mid}$, $1-\alpha=\tau/(R_\mathrm{leak}C)$ and $\tilde{\beta}=\tau I_\mathrm{u}/(kC)$, with $\tau$ the unit of time.
The leak thus guarantees $\alpha<1$, so that every line voltage relaxes toward the value set by the coupling term instead of growing without bound, and the bias current implements the offset term that keeps all line voltages centered around $V_\mathrm{mid}$ (\cref{sec: supp component form}).
The unit current $I_\mathrm{u}(t)$ is ramped up during operation, which gradually increases the coupling strength.

\begin{figure}
    \centering
    \includegraphics[width=\linewidth]{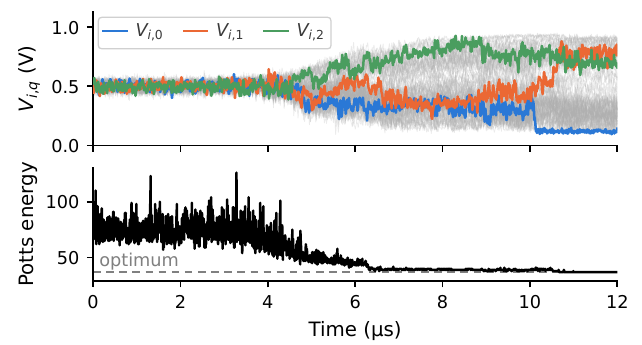}
\caption{Transient simulation of the analog SPM on a 30-vertex Max-3-Cut
instance `g05\_30.0'~\cite{deprins2025rudygraphs}. Top: the three line voltages $V_{i,q}$ of one spin
(colored) together with all other line voltages in the array (gray).
Bottom: the Potts energy, which decreases over time until it reaches the best possible solution (dashed line).
}
\label{fig: analog trace}
\end{figure}

The circuit benefits from the properties of the SPM model. First, whereas analog in-memory solvers often spend most of their area and power on multi-bit ADCs and DACs~\cite{shafiee2016isaac,cai2020power}, the SPM needs neither. In the SPM, the spins exchange only their discrete states, i.e., 1-bit signals. The WTA cells therefore replace the multi-bit ADCs, and each coupling reduces to switching a unit current with a single stored bit, which removes the DACs there. More generally, the coupling cell only stores the coupling strength and sends a proportional current to the line selected by the neighboring spin. This makes few demands on the memory: the coupling can be held in volatile CMOS storage, such as the flip-flop of \cref{fig:analog_design} or an SRAM cell, or in a non-volatile cell, for example a resistive or floating-gate device.
The only DACs are a few slow control DACs, shared by the whole array, that set $I_\mathrm{u}(t)$. Since they never convert the signals that the spins exchange, they add only a small, fixed overhead. Second, these 1-bit signals keep the circuit compatible with digital scaling techniques, such as decomposing large problems across tiles~\cite{hutchinson2024fpia,bhat2024hofpia,aadit2026}.
This contrasts with many other analog IMs~\cite{mcmahon2016fully,boehm2019poor,moy2022coupled,kalinin2025analog} and PMs~\cite{kalinin2018simulating,honari2022combinatorial,roychowdhury2022oscillator,cheng2025ising,frederiksen2026comparative}, in which the spins interact through continuous amplitudes or phases, so that these continuous values must be exchanged, either as analog signals or as multi-bit numbers.
The SPM thus combines the energy efficiency of analog computing with the scalability of digital solvers. Third, all spins evolve simultaneously in continuous time, regardless of the graph structure. This contrasts with probabilistic implementations such as p-dits, which can only update non-interacting variables in parallel, so that their parallelism decreases as the graph becomes denser~\cite{aadit2022massively,duffee2025pdits,callahanCoray2026restoring}.

We implemented the design of \cref{fig:analog_design} in a TSMC 28~nm CMOS process and simulated it at the transistor level with Cadence Spectre. \cref{fig: analog trace} visualizes the transient simulation of a 30-vertex Max-3-Cut instance with 225 edges.  The line voltages of each spin separate as the coupling grows, and the winner-take-all cells settle into a configuration whose Potts energy equals that of the best possible solution.

This confirms that the circuit carries out the SPM dynamics end to end, from the stored couplings to the winner-take-all outputs. A time- and energy-to-solution as in \cref{fig: FPGA: TTS and ETS} is defined through the success probability over many runs, and quantifying it for the analog circuit is ongoing work. Preliminary transient simulations on a 20-vertex instance already indicate an energy-to-solution more than two orders of magnitude below that of the FPGA.

\section{Application to protein sequence design}
\label{sec:protein}

\begin{figure*}[tb]
    \centering
    \includegraphics[width=\linewidth]{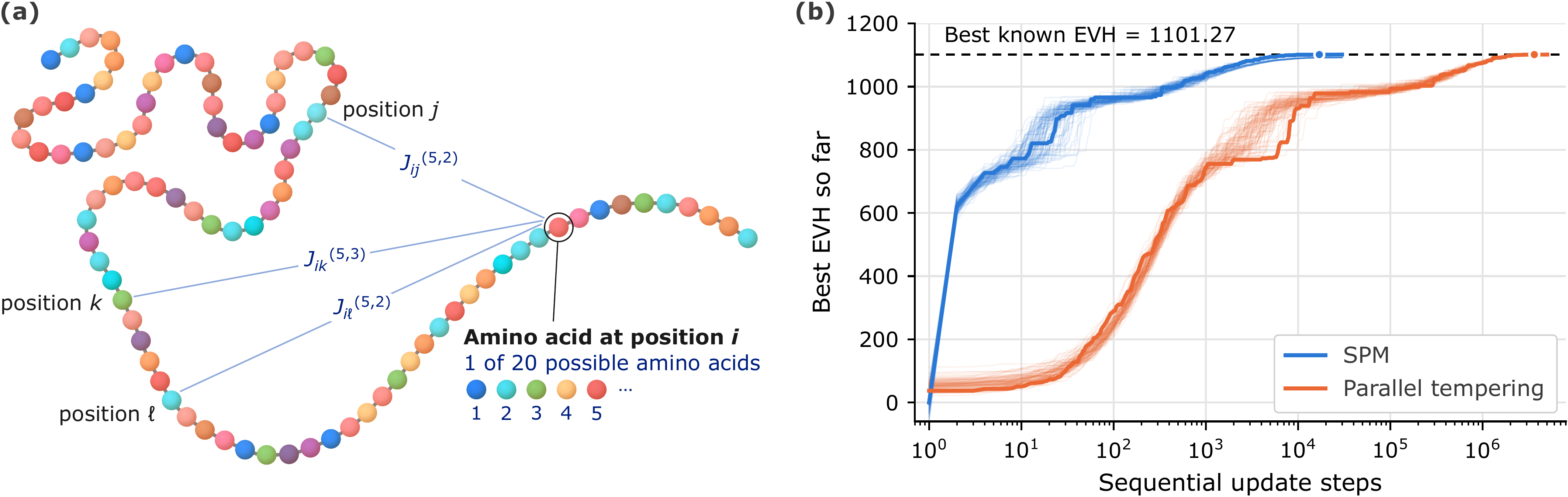}
    \caption{
(a) Protein sequence design as a Potts problem~\cite{fram2024simultaneous}. Each position in the chain carries one of 20 amino acids, and every pair of positions is coupled through a matrix $J_{ij}^{(ab)}$ that depends on the amino acids at both positions.
(b) Convergence of the SPM and of the parallel tempering (PT) procedure of Ref.~\cite{fram2024simultaneous} toward the target EVH (dashed line, 1101.27). Each curve shows the highest EVH that a run has found up to a given number of sequential update steps. For PT, each curve is the best EVH among its 19 replicas. Faint lines show all 100 runs of each method, and the thick line shows the run with the median number of steps to the target, with a dot where it reached it. The median SPM run reaches the target more than 200 times earlier than the median PT run. Correcting for the different success rates gives a factor of 50 (\cref{sec:protein}).
}
    \label{fig:protein}
\end{figure*}

We now apply the SPM to a protein design problem from Fram \textit{et al.}~\cite{fram2024simultaneous}, who simultaneously improved several functional properties of the enzyme TEM-1 $\beta$-lactamase. This problem extends our results in two directions: it has 20 states per variable, and it is described by a generalized Potts model, in which the contribution of a pair of spins depends on which states they take.

This problem searches for sequences with a high predicted fitness, using an evolutionary model inferred from a multiple sequence alignment of naturally occurring $\beta$-lactamases. The model covers $N=252$ positions of the protein, each of which contains one of $k=20$ amino acids, and it couples every pair of positions (\cref{fig:protein}a). A candidate sequence $\boldsymbol{s}$ is scored by its evolutionary Hamiltonian (EVH), which is the negative of the so-called generalized Potts model:
\begin{equation}
\begin{split}
    \mathcal{H}_\text{GP}(\boldsymbol{s}) = -\mathrm{EVH}(\boldsymbol{s}) = {}& -\sum_{i<j}^N \sum_{a,b=1}^{k} J_{ij}^{(ab)}\,\delta(s_i,a)\,\delta(s_j,b) \\
    & - \sum_{i=1}^N \sum_{a=1}^{k} h_i^{(a)}\,\delta(s_i,a) ~.
\end{split}
    \label{eq: generalized potts hamiltonian}
\end{equation}
Here, $J_{ij}^{(ab)}$ is the coupling between positions $i$ and $j$ when they carry the amino acids $a$ and $b$, and $h_i^{(a)}$ is the preference of position $i$ for amino acid $a$.

The SPM extends to this model directly. Each connected spin $j$ now contributes a separate coupling impulse for every candidate state of spin $i$, and these impulses are added to the local field:
\begin{equation}
\frac{d\bar{v}_i}{dt}= (\alpha - 1) \bar{v}_i
+ \beta \sum_{a=1}^{k} \left[ h_i^{(a)} + \sum_{j=1}^N \sum_{b=1}^{k} J_{ij}^{(ab)}\,\delta(s_j,b) \right] \bar{e}_a
+ \bar{\eta} ~,
\label{eq: generalized SPM update eq}
\end{equation}
where $s_j$ denotes the discrete state of spin $j$, and $\bar{e}_a$ the unit vector that points from the origin to the simplex corner of state $a$.

Fram \textit{et al.} maximized the EVH with annealed Gibbs parallel tempering (PT) over 19 replicas. We take the highest EVH they obtained, 1101.27, as the target for comparison with the SPM (\cref{fig:protein}b).
Each SPM step updates all 252 positions at once. Since the couplings are dense, chromatic Gibbs sampling offers no such parallelism: no two positions are conditionally independent, so each one has to be updated on its own. A PT step therefore updates a single position in each of the 19 replicas, which is the only parallelism available to it. Both solvers thus treat the parallelism available within a method as free.
Out of 100 SPM runs, 70 reach the target, the fastest after 12,806 Euler steps. The other runs all end within 0.9\% of the target. All 100 PT runs reach the target, the fastest after $2.9\times10^6$ steps.
Measured by the iterations-to-solution of \cref{eq: tts}, i.e., 99\% success with optimal restarts, the SPM needs $8.2\times10^4$ steps against $4.1\times10^6$ for PT, which is about 50 times fewer. Further details are given in Supplementary \cref{sec: supp protein}.

\section{Conclusion}
\label{sec:conclusion}
We have shown that the underperformance of earlier analog PMs is not inherent to analog multi-state optimization, but stems from how they represent and couple their spins. Arranging the Potts states on a circle biases transitions toward neighboring states, and letting spins interact through unequal amplitudes distorts the energy that the dynamics minimize. The SPM removes both of these biases: its states lie at the corners of a regular simplex, and its spins interact only through their discrete states.

This yields a clear gain in solution quality. In our benchmark, the SPM is the first PM to surpass the IM baseline. On the full Gset benchmark for Max-$k$-Cut, it reaches all proven optima and improves 98 best known solutions for $k\in\{3,4,5\}$, with improvements that grow with $k$. The SPM achieves this with a single hardware-aligned differential equation, whereas the best software heuristics combine several code-based search operators.

We demonstrated the SPM's potential for hardware acceleration. On an FPGA, the SPM needs about the same number of iterations as in double precision on a CPU, while reaching the optimal solution about $100\times$ faster and with about $1000\times$ less energy. Our continuous-time analog circuit needs no multi-bit data converters, since the spins exchange only 1-bit signals.
We verified its functionality through a transistor-level simulation in a TSMC 28~nm process.

Beyond the Max-$k$-Cut benchmark, we applied the SPM to a protein sequence design problem with 20 states per variable and dense, state-dependent couplings. It recovered the best sequence of the original study with about 50 times fewer sequential update steps than the parallel tempering procedure used there.

These results open several directions. On the algorithmic side, the SPM can readily adopt dynamical extensions developed for analog IMs, such as momentum~\cite{goto2021high} and chaotic amplitude control~\cite{leleu2019destabilization}, which may further improve its solution quality. On the hardware side, the next step is to fabricate the analog circuit and measure its performance on chip. 

\section{Author contributions}
R.D.P. conceived the SPM, developed the theory, performed the benchmark simulations, analyzed the results, and wrote the manuscript. S.A. and G.C. helped R.D.P. to develop the FPGA implementation and the analog circuit design, and S.A. performed the analog simulations in 28\,nm technology. K.K. performed the simulations of the protein fitness application. T.V.V. contributed to the benchmarking methodology.
T.V.V., G.C., and P.B. supervised the project. All authors discussed the results and reviewed the manuscript.

\section{Additional information}
{\bf Competing interests:} The authors declare no competing interests.\\

{\bf Acknowledgments:}
We thank Fabian Böhm for helpful discussions.
This research was funded by the Horizon Europe framework (Prometheus project 101070195) and by the Research Foundation Flanders (FWO) under grants G028618N, G029519N, G0A6L25N, and G006020N. Additional funding was provided by the EOS project `Photonic Ising Machines'. This project (EOS number 40007536) has received funding from the FWO and F.R.S.-FNRS under the Excellence of Science (EOS) programme.
The resources and services used in this work were provided by the VSC (Flemish Supercomputer Center), funded by the Research Foundation - Flanders (FWO) and the Flemish Government.

\bibliographystyle{unsrtnat}
\bibliography{references}
\clearpage

\renewcommand{\theequation}{S.\arabic{equation}}
\renewcommand{\thetable}{S\arabic{table}}
\renewcommand{\thefigure}{S\arabic{figure}}
\renewcommand{\thesection}{S.\arabic{section}}
\setcounter{equation}{0}
\setcounter{figure}{0}
\setcounter{section}{0}

\onecolumngrid

\vspace*{1cm}
\begin{center}
  {\LARGE \bfseries Supplementary Material}
\end{center}
\vspace{0.5cm}

\section{Numerical integration methods}
\label{sec: supp simulation}
We integrate \cref{eq:SPM update eq} with the Euler-Maruyama method, updating all spins simultaneously:
\begin{equation}
\bar{v}_i^{\,n+1} = \bar{v}_i^{\,n} + \Delta t \left[ (\alpha-1)\,\bar{v}_i^{\,n} + \beta_n \sum_{j=1}^N J_{ij}\,\bar{\pi}(\bar{v}_j^{\,n}) \right] + \gamma\, \bar{\xi}_i^{\,n},
\label{eq: euler maruyama}
\end{equation}
where $\Delta t = 0.01$ is the (dimensionless) time step and $\gamma = 10^{-3}$ the noise strength. Each of the $k-1$ components of $\bar{\xi}_i^{\,n}$ is sampled independently from a normal distribution with zero mean and standard deviation $\sqrt{\Delta t}$. The coupling strength increases linearly over time:
\begin{equation}
\beta_{n+1} = \beta_n + v_\beta\, \Delta t,
\label{eq: beta annealing}
\end{equation}
starting from $\beta_0 = 0$, with $v_\beta$ the annealing rate. All spins start around the origin. A run ends after $t_\mathrm{max}/\Delta t$ steps, with $t_\text{max} = 1000$.

Because $\bar{\pi}$ is scale invariant, rescaling the $\bar{v}_i$ leaves the spin states unchanged and divides both $\beta_n$ and $\gamma$ by the same factor, so only their ratio matters. We therefore also tested annealing $\gamma$ downward at fixed $\beta$, which gave results similar to those in \cref{fig:solver_comparison}.

We tune the hyperparameters $\alpha$ and $v_\beta$ with a Bayesian optimizer, i.e., the tree-structured Parzen estimator of Optuna~\cite{akiba2019optuna} with default settings.

For the cut values reported in \cref{tab:combined_cut_values} and \cref{fig:solver_comparison}b, the search ranges are $\alpha \in [-120, 50]$ (uniform) and $v_\beta \in [10^{-7}, 10^{-1}]$ (log-uniform). We run 300 trials per instance. Each trial consists of 30 independent runs, and its objective is the median relative gap $(C^\ast - C)/C^\ast$, with $C$ the cut found in a run and $C^\ast$ the best known cut value prior to this work~\cite{ma2017multiple, shao2026parallel, garvardt2024parameterized}.
With the hyperparameters of the best trial, we perform 3000 additional independent runs per instance.

For the results in \cref{fig: FPGA: TTS and ETS}, the target is the known optimal cut. We report the time needed to reach it with 99\% probability, assuming optimal restarts:
\begin{equation}
\mathrm{TTS} = \min_{0<T\leq t_\mathrm{max}} \; T\,\frac{\log(0.01)}{\log\left(1-P(T)\right)},
\label{eq: tts}
\end{equation}
where $P(T)$ is the fraction of runs that reached the target within time $T$. If $P(T) \geq 0.99$, the factor $\log(0.01)/\log(1-P(T))$ is replaced by 1. The iterations-to-solution (ITS) is defined in the same way, with $T$ counted in integration steps instead of time.

The CPU results in \cref{fig: FPGA: TTS and ETS} are obtained with a double-precision Python implementation of the SPM, compiled with Numba and run on an AMD EPYC 9654 processor. The solver is single-threaded: the reported ITS, TTS, and ETS refer to one solver instance with optimal restarts.
The hyperparameters are tuned with ITS as the objective, estimated from 1000 independent runs per trial.
The reported ITS, TTS, and ETS are computed from 10\,000 independent runs at the optimal hyperparameters.

On the FPGA, the hyperparameters are tuned on a bit-exact software model of the FPGA design, and the best configuration is run on the hardware without changes.
The FPGA design differs from the CPU implementation in two ways. First, the time step, the gain $\alpha - 1$, and the noise amplitude are powers of two. Second, the noise is uniformly distributed, generated by one xorshift random number generator per spin component.

\section{Reformulated SPM model for ease of implementation}
\label{sec: supp component form}

For implementation, it is convenient to rewrite the SPM update rule (\cref{eq:SPM update eq}) using $k$ linearly dependent components per spin instead of the $k-1$ original coordinates. In this form, the map $\bar{\pi}$ reduces to selecting the largest component of each spin, i.e., a winner-take-all operation. We now derive this alternative form.

We define the $k$ components of spin $i$ as its projections onto the unit vectors $\bar{e}_q$, which point from the origin to the corners of the simplex:
\begin{equation}
x_{i,q} = \bar{e}_q\cdot\bar{v}_i ~.
\label{eq: components}
\end{equation}
Unlike the $k-1$ coordinates of $\bar{v}_i$, these $k$ components are linearly dependent: the simplex is centered at the origin, so $\sum_q \bar{e}_q = \bar{0}$, and therefore $\sum_q x_{i,q} = 0$.

Since all $\bar{e}_q$ have unit length, the simplex corner nearest to $\bar{v}_i$ is the one whose vector $\bar{e}_q$ has the largest projection onto $\bar{v}_i$. In the new coordinates, the discrete state of spin $i$ is therefore the index of its largest component,
\begin{equation}
s_i = \arg\max_q \, x_{i,q} ~,
\end{equation}
such that $s_i \in \{1,\dots,k\}$.

To project the update rule onto these components, we need the inner products of the simplex vectors. They have unit length, and since the simplex is centered at the origin, $\sum_q \bar{e}_q = \bar{0}$. By symmetry, all pairs of different vectors have the same inner product $c$, so that $0 = \bar{e}_a\cdot\sum_q \bar{e}_q = 1 + (k-1)\,c$ and therefore $c = -1/(k-1)$. In short,
\begin{equation}
\bar{e}_a\cdot\bar{e}_b = \frac{k\,\delta(a,b)-1}{k-1} ~.
\label{eq: corner inner product}
\end{equation}

Taking the inner product of \cref{eq:SPM update eq} with $\bar{e}_q$, and using \cref{eq: corner inner product}, gives:
\begin{equation}
\frac{d x_{i,q}}{dt}= (\alpha-1)\, x_{i,q} + \tilde{\beta} \sum_{j=1}^N J_{ij} \left( k\, \delta(q,s_j)-1 \right) + \eta_{i,q} ~,
\label{eq: SPM component form (suppl mat)}
\end{equation}
with $\tilde{\beta} = \beta/(k-1)$ and $\eta_{i,q}=\bar{e}_q\cdot\bar{\eta}$. Each spin thus interacts with the others only through the index of their largest component: spin $j$ pushes component $s_j$ of spin $i$ with weight $(k-1)\tilde{\beta}J_{ij}$ and all other components with weight $-\tilde{\beta}J_{ij}$.
\cref{eq: SPM component form (suppl mat)} describes exactly the same dynamics as \cref{eq:SPM update eq}, using $k$ linearly dependent components instead of $k-1$ independent coordinates, and an argmax (i.e., a winner-take-all operation in hardware implementations) instead of a search for the nearest simplex corner.

The $-1$ in the coupling term adds the same value, $-\tilde{\beta}\sum_j J_{ij}$, to all components of spin $i$. It therefore changes neither which component is largest nor the differences between the components, and it can be dropped without affecting the discrete states. We nevertheless keep it in our current hardware implementations. Without it, the components of each spin drift by a common offset that depends on $\sum_j J_{ij}$, which differs from spin to spin. With it, the coupling term sums to zero over $q$, so the components of every spin stay centered around zero, the reference level of the circuit, and all signals remain within its operating range.

\section{Best Max-$k$-Cut results on the Gset benchmark}
\label{sec: supp gset results}
\cref{tab:combined_cut_values} lists, for every Gset instance and $k\in\{3,4,5\}$, the best cut value obtained by the SPM, together with the best value reported before this work and the solvers that reached it~\cite{ma2017multiple, shao2026parallel, garvardt2024parameterized}. These are the values behind \cref{fig:solver_comparison}b. Over all 213 combinations of instance and $k$, the SPM improves the previous best value in 98 cases, matches it in 79, and falls short in 36. The balance shifts with $k$: for $k=3$, 19 improvements stand against 20 shortfalls; for $k=4$, 30 against 12; and for $k=5$, 49 against 4. The SPM also reaches all 25 proven optima, which are marked with an asterisk in the column `Gap'.
{\footnotesize
\setlength{\tabcolsep}{2.8pt}
\setlength{\LTleft}{0pt}
\setlength{\LTright}{0pt}
\setlength{\LTcapwidth}{0.97\textwidth}
\begin{longtable}{@{\extracolsep{\fill}}lrrrlrrrlrrrlr@{\hspace{0.5em}}}
\caption{Best Max-$k$-Cut results on all Gset instances for the SPM (this work), compared with the best result before this work. The column `Found by' lists the solver(s) that reached that reference value: a~=~MOH~\cite{ma2017multiple}, b~=~PEAF-ACMH~\cite{shao2026parallel}, c~=~PEAF-MMH~\cite{shao2026parallel}, d~=~ACMH~\cite{shao2026parallel}, e~=~MMH~\cite{shao2026parallel}, f~=~local search~\cite{garvardt2024parameterized}, g~=~ILP solver~\cite{garvardt2024parameterized}. Gap~=~SPM~$-$~`Before this work'. Bold SPM values are strictly better than the best result before this work. An asterisk in the column `Gap' marks a proven optimum: either every edge is cut, or the value matches the upper bound obtained with an ILP solver~\cite{garvardt2024parameterized}.} \label{tab:combined_cut_values} \\
\toprule
Graph & $|V|$ & \multicolumn{4}{c}{Max-3-Cut} & \multicolumn{4}{c}{Max-4-Cut} & \multicolumn{4}{c}{Max-5-Cut} \\
 \cmidrule(lr){3-6} \cmidrule(lr){7-10} \cmidrule(lr){11-14}
 & & SPM & \begin{tabular}[b]{@{}c@{}}Before\\this work\end{tabular} & \begin{tabular}[b]{@{}c@{}}Found\\by\end{tabular} & Gap & SPM & \begin{tabular}[b]{@{}c@{}}Before\\this work\end{tabular} & \begin{tabular}[b]{@{}c@{}}Found\\by\end{tabular} & Gap & SPM & \begin{tabular}[b]{@{}c@{}}Before\\this work\end{tabular} & \begin{tabular}[b]{@{}c@{}}Found\\by\end{tabular} & Gap \\
\midrule
\endfirsthead
\caption[]{continued} \\
\toprule
Graph & $|V|$ & \multicolumn{4}{c}{Max-3-Cut} & \multicolumn{4}{c}{Max-4-Cut} & \multicolumn{4}{c}{Max-5-Cut} \\
 \cmidrule(lr){3-6} \cmidrule(lr){7-10} \cmidrule(lr){11-14}
 & & SPM & \begin{tabular}[b]{@{}c@{}}Before\\this work\end{tabular} & \begin{tabular}[b]{@{}c@{}}Found\\by\end{tabular} & Gap & SPM & \begin{tabular}[b]{@{}c@{}}Before\\this work\end{tabular} & \begin{tabular}[b]{@{}c@{}}Found\\by\end{tabular} & Gap & SPM & \begin{tabular}[b]{@{}c@{}}Before\\this work\end{tabular} & \begin{tabular}[b]{@{}c@{}}Found\\by\end{tabular} & Gap \\
\midrule
\endhead
\midrule
\multicolumn{14}{r}{Continued on next page} \\
\midrule
\endfoot
\bottomrule
\endlastfoot
G1 & 800 & 15165 & 15165 & {\scriptsize abcde} & $0$ & 16804 & 16804 & {\scriptsize bc} & $0$ & 17705 & 17705 & {\scriptsize bce} & $0$ \\
G2 & 800 & 15172 & 15172 & {\scriptsize abcde} & $0$ & 16810 & 16810 & {\scriptsize bce} & $0$ & \textbf{17710} & 17707 & {\scriptsize bc} & $+3$ \\
G3 & 800 & 15173 & 15173 & {\scriptsize abcde} & $0$ & 16806 & 16806 & {\scriptsize abcde} & $0$ & \textbf{17704} & 17703 & {\scriptsize b} & $+1$ \\
G4 & 800 & 15184 & 15184 & {\scriptsize abcde} & $0$ & 16814 & 16814 & {\scriptsize abce} & $0$ & \textbf{17710} & 17709 & {\scriptsize ace} & $+1$ \\
G5 & 800 & 15193 & 15193 & {\scriptsize abcde} & $0$ & 16816 & 16816 & {\scriptsize abcde} & $0$ & 17711 & 17711 & {\scriptsize bce} & $0$ \\
G6 & 800 & 2632 & 2632 & {\scriptsize a} & $0$ & 2751 & 2751 & {\scriptsize a} & $0$ & 2781 & 2781 & {\scriptsize a} & $0$ \\
G7 & 800 & 2409 & 2409 & {\scriptsize a} & $0$ & 2515 & 2515 & {\scriptsize a} & $0$ & \textbf{2534} & 2533 & {\scriptsize a} & $+1$ \\
G8 & 800 & 2428 & 2428 & {\scriptsize a} & $0$ & 2525 & 2525 & {\scriptsize a} & $0$ & \textbf{2537} & 2535 & {\scriptsize a} & $+2$ \\
G9 & 800 & 2478 & 2478 & {\scriptsize a} & $0$ & 2585 & 2585 & {\scriptsize a} & $0$ & \textbf{2602} & 2601 & {\scriptsize a} & $+1$ \\
G10 & 800 & 2407 & 2407 & {\scriptsize a} & $0$ & 2510 & 2510 & {\scriptsize a} & $0$ & \textbf{2527} & 2526 & {\scriptsize a} & $+1$ \\
G11 & 800 & 671 & 671 & {\scriptsize g} & $0$\rlap{$^*$} & 677 & 677 & {\scriptsize a} & $0$\rlap{$^*$} & 677 & 677 & {\scriptsize a} & $0$ \\
G12 & 800 & 663 & 663 & {\scriptsize g} & $0$\rlap{$^*$} & 665 & 665 & {\scriptsize g} & $0$\rlap{$^*$} & 665 & 665 & {\scriptsize g} & $0$ \\
G13 & 800 & 688 & 688 & {\scriptsize g} & $0$\rlap{$^*$} & 690 & 690 & {\scriptsize a} & $0$\rlap{$^*$} & 690 & 690 & {\scriptsize a} & $0$ \\
G14 & 800 & 4012 & 4012 & {\scriptsize abcde} & $0$ & 4438 & 4440 & {\scriptsize acde} & $-2$ & 4640 & 4642 & {\scriptsize c} & $-2$ \\
G15 & 800 & 3983 & 3985 & {\scriptsize fg} & $-2$ & 4406 & 4407 & {\scriptsize bc} & $-1$ & \textbf{4609} & 4607 & {\scriptsize ce} & $+2$ \\
G16 & 800 & 3990 & 3992 & {\scriptsize bce} & $-2$ & 4413 & 4418 & {\scriptsize c} & $-5$ & 4616 & 4616 & {\scriptsize bde} & $0$ \\
G17 & 800 & 3986 & 3986 & {\scriptsize bcde} & $0$ & 4410 & 4415 & {\scriptsize bce} & $-5$ & \textbf{4612} & 4611 & {\scriptsize e} & $+1$ \\
G18 & 800 & 1207 & 1207 & {\scriptsize a} & $0$ & \textbf{1264} & 1262 & {\scriptsize fg} & $+2$ & \textbf{1273} & 1268 & {\scriptsize a} & $+5$ \\
G19 & 800 & 1081 & 1081 & {\scriptsize a} & $0$ & \textbf{1127} & 1121 & {\scriptsize a} & $+6$ & \textbf{1133} & 1132 & {\scriptsize a} & $+1$ \\
G20 & 800 & 1122 & 1122 & {\scriptsize a} & $0$ & 1168 & 1168 & {\scriptsize a} & $0$ & \textbf{1179} & 1172 & {\scriptsize a} & $+7$ \\
G21 & 800 & 1109 & 1109 & {\scriptsize a} & $0$ & \textbf{1157} & 1155 & {\scriptsize a} & $+2$ & \textbf{1169} & 1162 & {\scriptsize a} & $+7$ \\
G22 & 2{,}000 & 17169 & 17169 & {\scriptsize bcde} & $0$ & \textbf{18784} & 18776 & {\scriptsize ace} & $+8$ & \textbf{19563} & 19554 & {\scriptsize c} & $+9$ \\
G23 & 2{,}000 & \textbf{17174} & 17172 & {\scriptsize de} & $+2$ & \textbf{18784} & 18779 & {\scriptsize ce} & $+5$ & \textbf{19564} & 19558 & {\scriptsize a} & $+6$ \\
G24 & 2{,}000 & 17163 & 17163 & {\scriptsize cf} & $0$ & \textbf{18780} & 18775 & {\scriptsize c} & $+5$ & \textbf{19561} & 19555 & {\scriptsize a} & $+6$ \\
G25 & 2{,}000 & 17166 & 17166 & {\scriptsize b} & $0$ & \textbf{18782} & 18779 & {\scriptsize be} & $+3$ & \textbf{19563} & 19557 & {\scriptsize c} & $+6$ \\
G26 & 2{,}000 & 17158 & 17161 & {\scriptsize b} & $-3$ & \textbf{18779} & 18772 & {\scriptsize c} & $+7$ & \textbf{19560} & 19552 & {\scriptsize a} & $+8$ \\
G27 & 2{,}000 & \textbf{4022} & 4021 & {\scriptsize f} & $+1$ & \textbf{4205} & 4202 & {\scriptsize f} & $+3$ & \textbf{4245} & 4236 & {\scriptsize a} & $+9$ \\
G28 & 2{,}000 & \textbf{3978} & 3975 & {\scriptsize f} & $+3$ & \textbf{4158} & 4157 & {\scriptsize f} & $+1$ & \textbf{4191} & 4182 & {\scriptsize a} & $+9$ \\
G29 & 2{,}000 & \textbf{4110} & 4106 & {\scriptsize a} & $+4$ & \textbf{4303} & 4294 & {\scriptsize f} & $+9$ & \textbf{4339} & 4327 & {\scriptsize a} & $+12$ \\
G30 & 2{,}000 & \textbf{4121} & 4119 & {\scriptsize a} & $+2$ & \textbf{4313} & 4308 & {\scriptsize f} & $+5$ & \textbf{4348} & 4340 & {\scriptsize a} & $+8$ \\
G31 & 2{,}000 & \textbf{4008} & 4005 & {\scriptsize f} & $+3$ & \textbf{4186} & 4176 & {\scriptsize f} & $+10$ & \textbf{4220} & 4211 & {\scriptsize a} & $+9$ \\
G32 & 2{,}000 & 1664 & 1666 & {\scriptsize g} & $-2$ & 1679 & 1679 & {\scriptsize g} & $0$\rlap{$^*$} & 1679 & 1679 & {\scriptsize g} & $0$ \\
G33 & 2{,}000 & 1634 & 1636 & {\scriptsize g} & $-2$ & 1644 & 1644 & {\scriptsize g} & $0$\rlap{$^*$} & 1644 & 1644 & {\scriptsize g} & $0$ \\
G34 & 2{,}000 & 1615 & 1616 & {\scriptsize g} & $-1$ & 1623 & 1623 & {\scriptsize g} & $0$\rlap{$^*$} & 1623 & 1623 & {\scriptsize g} & $0$ \\
G35 & 2{,}000 & 10049 & 10051 & {\scriptsize e} & $-2$ & 11116 & 11118 & {\scriptsize c} & $-2$ & \textbf{11627} & 11626 & {\scriptsize e} & $+1$ \\
G36 & 2{,}000 & 10035 & 10044 & {\scriptsize e} & $-9$ & 11108 & 11115 & {\scriptsize c} & $-7$ & 11620 & 11621 & {\scriptsize e} & $-1$ \\
G37 & 2{,}000 & 10053 & 10062 & {\scriptsize c} & $-9$ & 11124 & 11124 & {\scriptsize e} & $0$ & \textbf{11636} & 11633 & {\scriptsize c} & $+3$ \\
G38 & 2{,}000 & 10044 & 10051 & {\scriptsize e} & $-7$ & \textbf{11119} & 11117 & {\scriptsize ce} & $+2$ & \textbf{11632} & 11627 & {\scriptsize c} & $+5$ \\
G39 & 2{,}000 & 2903 & 2903 & {\scriptsize a} & $0$ & \textbf{3029} & 3007 & {\scriptsize f} & $+22$ & \textbf{3055} & 3022 & {\scriptsize a} & $+33$ \\
G40 & 2{,}000 & \textbf{2875} & 2871 & {\scriptsize f} & $+4$ & \textbf{2985} & 2978 & {\scriptsize f} & $+7$ & \textbf{3013} & 2986 & {\scriptsize a} & $+27$ \\
G41 & 2{,}000 & 2881 & 2888 & {\scriptsize f} & $-7$ & \textbf{3003} & 2986 & {\scriptsize f} & $+17$ & \textbf{3029} & 2986 & {\scriptsize af} & $+43$ \\
G42 & 2{,}000 & 2978 & 2980 & {\scriptsize a} & $-2$ & \textbf{3108} & 3095 & {\scriptsize f} & $+13$ & \textbf{3145} & 3109 & {\scriptsize a} & $+36$ \\
G43 & 1{,}000 & 8573 & 8573 & {\scriptsize abcde} & $0$ & 9376 & 9377 & {\scriptsize cefg} & $-1$ & \textbf{9771} & 9770 & {\scriptsize ace} & $+1$ \\
G44 & 1{,}000 & 8571 & 8571 & {\scriptsize abcde} & $0$ & 9379 & 9379 & {\scriptsize ace} & $0$ & 9772 & 9772 & {\scriptsize a} & $0$ \\
G45 & 1{,}000 & 8566 & 8566 & {\scriptsize abcde} & $0$ & 9377 & 9377 & {\scriptsize bfg} & $0$ & \textbf{9773} & 9771 & {\scriptsize ace} & $+2$ \\
G46 & 1{,}000 & 8568 & 8568 & {\scriptsize abcde} & $0$ & 9379 & 9379 & {\scriptsize ce} & $0$ & \textbf{9777} & 9774 & {\scriptsize a} & $+3$ \\
G47 & 1{,}000 & 8572 & 8572 & {\scriptsize abcde} & $0$ & 9381 & 9382 & {\scriptsize be} & $-1$ & \textbf{9776} & 9775 & {\scriptsize a} & $+1$ \\
G48 & 3{,}000 & 6000 & 6000 & {\scriptsize abcde} & $0$\rlap{$^*$} & 6000 & 6000 & {\scriptsize abcde} & $0$\rlap{$^*$} & 6000 & 6000 & {\scriptsize abcde} & $0$\rlap{$^*$} \\
G49 & 3{,}000 & 6000 & 6000 & {\scriptsize abcde} & $0$\rlap{$^*$} & 6000 & 6000 & {\scriptsize abcde} & $0$\rlap{$^*$} & 6000 & 6000 & {\scriptsize abcde} & $0$\rlap{$^*$} \\
G50 & 3{,}000 & 6000 & 6000 & {\scriptsize abcde} & $0$\rlap{$^*$} & 6000 & 6000 & {\scriptsize abcde} & $0$\rlap{$^*$} & 6000 & 6000 & {\scriptsize abcde} & $0$\rlap{$^*$} \\
G51 & 1{,}000 & 5031 & 5039 & {\scriptsize ce} & $-8$ & 5574 & 5576 & {\scriptsize e} & $-2$ & 5836 & 5838 & {\scriptsize c} & $-2$ \\
G52 & 1{,}000 & 5041 & 5045 & {\scriptsize e} & $-4$ & 5584 & 5588 & {\scriptsize c} & $-4$ & \textbf{5844} & 5842 & {\scriptsize e} & $+2$ \\
G53 & 1{,}000 & 5039 & 5045 & {\scriptsize bcde} & $-6$ & \textbf{5583} & 5582 & {\scriptsize c} & $+1$ & \textbf{5842} & 5838 & {\scriptsize ce} & $+4$ \\
G54 & 1{,}000 & 5035 & 5040 & {\scriptsize be} & $-5$ & 5582 & 5584 & {\scriptsize e} & $-2$ & \textbf{5840} & 5839 & {\scriptsize e} & $+1$ \\
G55 & 5{,}000 & 12424 & 12432 & {\scriptsize g} & $-8$ & 12498 & 12498 & {\scriptsize abcde} & $0$\rlap{$^*$} & 12498 & 12498 & {\scriptsize abcde} & $0$\rlap{$^*$} \\
G56 & 5{,}000 & \textbf{4760} & 4757 & {\scriptsize f} & $+3$ & \textbf{4951} & 4935 & {\scriptsize f} & $+16$ & \textbf{5011} & 4971 & {\scriptsize a} & $+40$ \\
G57 & 5{,}000 & \textbf{4109} & 4103 & {\scriptsize g} & $+6$ & 4145 & 4145 & {\scriptsize g} & $0$ & 4144 & 4145 & {\scriptsize g} & $-1$ \\
G58 & 5{,}000 & 25203 & 25222 & {\scriptsize e} & $-19$ & 27891 & 27894 & {\scriptsize c} & $-3$ & \textbf{29183} & 29174 & {\scriptsize e} & $+9$ \\
G59 & 5{,}000 & \textbf{7301} & 7276 & {\scriptsize f} & $+25$ & \textbf{7608} & 7546 & {\scriptsize f} & $+62$ & \textbf{7686} & 7566 & {\scriptsize a} & $+120$ \\
G60 & 7{,}000 & 17066 & 17076 & {\scriptsize a} & $-10$ & 17148 & 17148 & {\scriptsize abcde} & $0$\rlap{$^*$} & 17148 & 17148 & {\scriptsize abcde} & $0$\rlap{$^*$} \\
G61 & 7{,}000 & \textbf{6862} & 6861 & {\scriptsize f} & $+1$ & \textbf{7153} & 7114 & {\scriptsize f} & $+39$ & \textbf{7246} & 7188 & {\scriptsize a} & $+58$ \\
G62 & 7{,}000 & \textbf{5723} & 5710 & {\scriptsize f} & $+13$ & 5788 & 5788 & {\scriptsize g} & $0$ & 5788 & 5788 & {\scriptsize g} & $0$ \\
G63 & 7{,}000 & 35323 & 35330 & {\scriptsize b} & $-7$ & \textbf{39096} & 39089 & {\scriptsize f} & $+7$ & \textbf{40909} & 40876 & {\scriptsize e} & $+33$ \\
G64 & 7{,}000 & \textbf{10492} & 10443 & {\scriptsize a} & $+49$ & \textbf{10960} & 10819 & {\scriptsize f} & $+141$ & \textbf{11072} & 10896 & {\scriptsize a} & $+176$ \\
G65 & 8{,}000 & \textbf{6545} & 6535 & {\scriptsize g} & $+10$ & \textbf{6599} & 6579 & {\scriptsize g} & $+20$ & \textbf{6599} & 6579 & {\scriptsize g} & $+20$ \\
G66 & 9{,}000 & \textbf{7469} & 7443 & {\scriptsize g} & $+26$ & \textbf{7543} & 7522 & {\scriptsize g} & $+21$ & \textbf{7544} & 7522 & {\scriptsize g} & $+22$ \\
G67 & 10{,}000 & \textbf{8155} & 8141 & {\scriptsize g} & $+14$ & \textbf{8241} & 8220 & {\scriptsize g} & $+21$ & \textbf{8241} & 8220 & {\scriptsize g} & $+21$ \\
G70 & 10{,}000 & 9999 & 9999 & {\scriptsize abcde} & $0$\rlap{$^*$} & 9999 & 9999 & {\scriptsize abcde} & $0$\rlap{$^*$} & 9999 & 9999 & {\scriptsize abcde} & $0$\rlap{$^*$} \\
G72 & 10{,}000 & \textbf{8258} & 8244 & {\scriptsize g} & $+14$ & \textbf{8344} & 8337 & {\scriptsize g} & $+7$ & \textbf{8345} & 8337 & {\scriptsize g} & $+8$ \\
G77 & 14{,}000 & \textbf{11669} & 11632 & {\scriptsize f} & $+37$ & \textbf{11795} & 11712 & {\scriptsize f} & $+83$ & \textbf{11799} & 11712 & {\scriptsize f} & $+87$ \\
G81 & 20{,}000 & \textbf{16457} & 16392 & {\scriptsize f} & $+65$ & \textbf{16630} & 16525 & {\scriptsize f} & $+105$ & \textbf{16633} & 16525 & {\scriptsize f} & $+108$ \\
\end{longtable}
}

\section{Distributions of solver comparison on Gset graphs G1-G5}
\begin{figure*}[h!]
    \centering
    \input{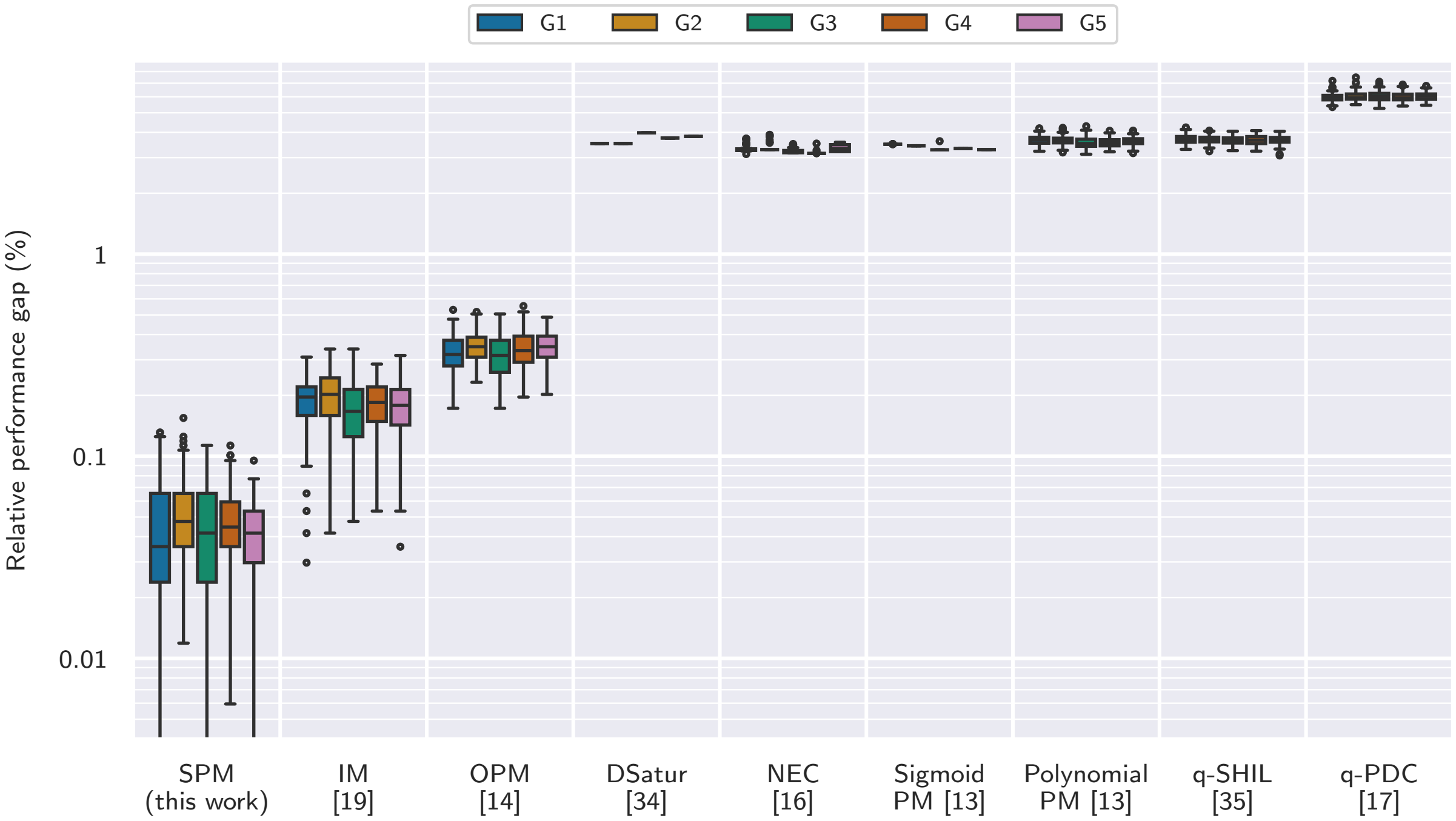}
    \caption{
    Per-instance performance distributions of multiple solvers applied to the Max-4-Cut problem on the first five instances of the Gset benchmark set~\cite{Gset}, complementing \cref{fig:solver_comparison}(a). Performance is measured as the gap relative to the best known results prior to this work~\cite{ma2017multiple, shao2026parallel, garvardt2024parameterized}. Each boxplot contains 100 runs. For the SPM, 25 of the 500 runs reach a gap of exactly zero. This is why the whiskers for G1, G3 and G5 run off the lower edge. DSatur is deterministic and therefore yields a single value per instance.
    }
    \label{fig:supp_solver_comparison_per_instance}
\end{figure*}

\cref{fig:supp_solver_comparison_per_instance} shows the per-instance distributions behind the medians in \cref{fig:solver_comparison}a.

\section{Protein sequence design}
\label{sec: supp protein}
This section provides the details of the application of \cref{sec:protein}.
The evolutionary model of Ref.~\cite{fram2024simultaneous} was inferred from a multiple sequence alignment of naturally occurring $\beta$-lactamases. It covers $N=252$ aligned positions of TEM-1 $\beta$-lactamase, each of which takes one of $k=20$ amino acids, and it contains a coupling matrix $J_{ij}^{(ab)}$ for every pair of positions, together with a field $h_i^{(a)}$ for every position. All pairs of positions are coupled, so the model is fully connected.

The SPM is integrated as in \cref{sec: supp simulation}, with $\Delta t = 0.01$ and $t_\mathrm{max}=300$, i.e., $30\,000$ Euler steps per run. All spins start around the origin. The coupling strength is annealed linearly from $\beta_\text{start}$ to $\beta_\text{stop}$ over the run, which fixes the annealing rate at $v_\beta = (\beta_\text{stop}-\beta_\text{start})/t_\mathrm{max}$. We tune $\alpha$, $\beta_\text{stop}$, the ratio $\beta_\text{start}/\beta_\text{stop}$ and the noise strength $\gamma$ with Optuna's Bayesian optimizer, with default settings~\cite{akiba2019optuna}. The search ranges are $\alpha \in [-150, 5]$ (uniform), $\beta_\text{stop} \in [10^{-4}, 10^{2}]$ (log-uniform), $\beta_\text{start}/\beta_\text{stop} \in [0, 1]$ (uniform) and $\gamma \in [10^{-6}, 10^{-1}]$ (log-uniform). We run 120 trials, each consisting of 30 independent runs, with the median relative gap $(\mathrm{EVH}^\ast-\mathrm{EVH})/\mathrm{EVH}^\ast$ as the objective, where $\mathrm{EVH}^\ast$ is the target. With the hyperparameters of the best trial, we perform the 100 independent runs reported in \cref{sec:protein}.

For the PT baseline, we rerun the annealed Gibbs parallel tempering procedure published with
Ref.~\cite{fram2024simultaneous}, with its settings unchanged: 19 replicas at inverse temperatures
$\beta = 0.1, 0.15, \dots, 1.0$, multiplied by $1.002$ after every sweep, and a swap attempt
between neighboring replicas after every sweep. One sweep performs $Nk = 5040$ single-site Gibbs
updates per replica, each at a position drawn uniformly at random, so a run of 1000 sweeps amounts
to $5\,040\,000$ updates per replica.

\end{document}